\documentclass[aps,pra,superscriptaddress,twocolumn]{revtex4-2}

\usepackage{graphicx}% Include figure files
\usepackage{dcolumn}% Align table columns on decimal point
\usepackage{bm}% bold math
\usepackage{physics}
\usepackage{color}
\usepackage[dvipsnames]{xcolor}
\usepackage{url}
\usepackage{hyperref}
\hypersetup{%
   pdfpagemode=UseNone, %FullScreen,
   pdfstartpage=1,
   pdfmenubar=true,
   pdftoolbar=true,
   colorlinks = true,
   linkcolor=blue,
   citecolor=blue,
   urlcolor=blue,
   bookmarksopen=false
 }
\usepackage[normalem]{ulem}
\usepackage{bbold}
\usepackage{amsfonts}
\usepackage{comment}
\usepackage{lipsum}

\begin{document}

%\preprint{APS/..}

\title{Instability of the vortex state in {a trapped} attractive two-dimensional Bose gas}% 

\author{Michał Suchorowski}
 \email{m.suchorowski@uw.edu.pl}
\affiliation{%
  Faculty of Physics, University of Warsaw, Pasteura 5, 02-093 Warsaw, Poland
}%
\author{Dmitry  S. Petrov}
\affiliation{Universit\'e Paris-Saclay, CNRS, LPTMS, 91405 Orsay, France}
\author{Michał Tomza}
\affiliation{Faculty of Physics, University of Warsaw, Pasteura 5, 02-093 Warsaw, Poland
}%
\author{Artem G. Volosniev}
\email{artem@phys.au.dk }
\affiliation{Department of Physics and Astronomy, Aarhus University, Ny Munkegade 120, DK-8000 Aarhus C, Denmark
}%

\date{\today}% It is always \today, today,

\begin{abstract}
We study vortex states of a single-component {harmonically trapped} attractive Bose gas in two dimensions using a generalized Gross-Pitaevskii equation that includes the leading beyond-mean-field effects. We show that these states are always energetically unstable. They are also dynamically unstable beyond a certain interaction threshold. We identify the lower-energy states behind these instabilities, namely the center-of-mass rotation of a single droplet and a twofold-modulated state that evolves into a rotating droplet pair, and map their stability as a function of the interaction strength, { from the trap-dominated to the self-bound regime.} Our predictions can be tested in quench dynamics from a noninteracting vortex, where the azimuthal perturbations grow at a rate set by the instantaneous vortex size and by the Bogoliubov spectrum of the stationary vortex.
\end{abstract}
\maketitle

\section{Introduction}
\label{sec:intro}
In two dimensions (2D), zero-range attraction supports many-boson bound states that are universal~\cite{HammerPRL2004,rajeev1999a,BazakIOP2018,Lee2006,frank2026}: for large particle numbers, their density profile has a shape independent of the number of particles, $N$, while $N$, together with the two-body binding energy $B_2$, sets their size. However, direct observation of this universality is challenging: as $N$ increases, the size of the bound state shrinks exponentially and soon becomes comparable to the effective range of the interaction, where the zero-range description no longer applies~\cite{Blume2005}. Recently, some of us argued that excited states of 2D bosonic droplets, such as vortex states, are also universal and shrink more slowly with $N$ than the ground state~\cite{SuchorowskiPRL2026}. For the singly quantized vortex, the root-mean-square radius scales as $e^{-0.26N}$, compared with $  e^{-1.07 N}$ for the ground state. The vortex therefore reaches the effective range only at about four times the number of particles, which motivates exploring vortex states to observe this universality.

However, vortex states are often subject to an azimuthal dynamical instability~\cite{DESYATNIKOV2005291, PuPRA1999}, in which angular perturbations grow exponentially and change the state's spatial structure. For example, in optical vortex beams the growing azimuthal modulation breaks the ring into fragments~\cite{BigelowPRL2004}, and in a single-component Bose gas a doubly quantized vortex splits into two singly quantized ones~\cite{ShinPRL2004}. Because stability depends crucially on the form of the nonlinearity, each system must be examined separately. In binary Bose mixtures~\cite{LiPRA2018, KartashovPRA2018} and dipolar gases~\cite{CidrimPRA2018, LiPRL2024}, for instance, beyond-mean-field corrections give rise to self-bound vortex droplets that in certain regimes are stable against azimuthal perturbations. 

\begin{figure}
 \includegraphics[width=0.48\textwidth]{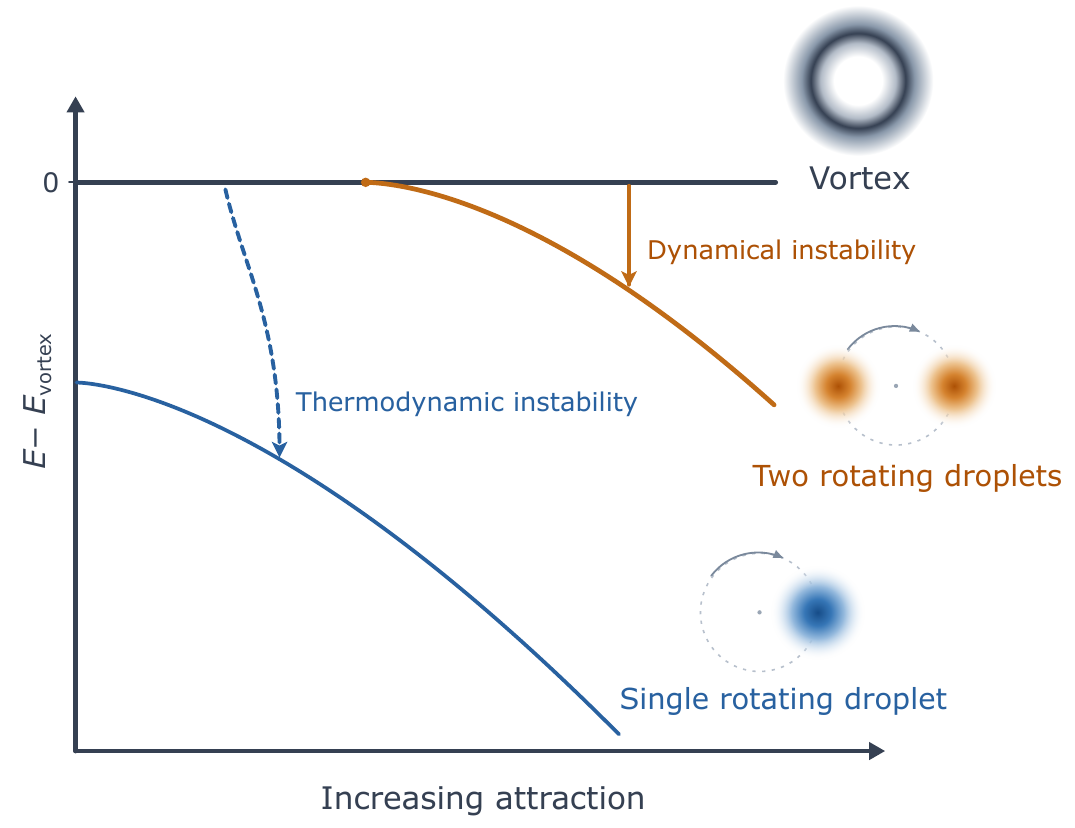}
 \caption{Graphical representation of the energy spectrum of the investigated system, showing the emergence of the two-rotating-droplet energy branch responsible for the vortex dynamical instability and the always-present single-rotating-droplet state, which leads to thermodynamic instability. The extended stability diagram is presented in Fig.~\ref{fig:fig7_summary}.}
    \label{fig:fig1_abstract}
\end{figure}

In this work, we investigate the stability of the universal 2D vortex state in a harmonic trap using the generalized Gross-Pitaevskii equation (gGPE)~\cite{SuchorowskiPRL2026}, which incorporates the leading beyond-mean-field effects~\cite{Petrov2024} into the energy functional. {We find that the vortex remains dynamically unstable in the universal regime despite the beyond-mean-field corrections, motivating our study of its decay.} Below the collapse threshold of the standard Gross-Pitaevskii equation (GPE)~\cite{CarrPRL2006,Guo2013,Pego2002Spectrally}, the dynamical instability of a trapped vortex closely follows the standard GPE results~\cite{SaitoPRL2002, SaitoPRA2004, LashkinPRA2008, MihalachePRA2006}; see Fig.~\ref{fig:fig1_abstract}. The key difference from the previous studies is that the gGPE contains an intrinsic energy scale, set by  $B_2$, which gives the instability well-defined time scales even beyond this threshold and allows us to characterize the states into which the vortex decays.

The paper is structured as follows. Section~\ref{sec:model} describes the theoretical model with the gGPE. Section~\ref{sec:vortex} discusses the stationary vortex solutions and their stability. Section~\ref{sec:droplets} describes the energy branches and their connection to compact droplet states. Section~\ref{sec:dynamics} shows and discusses the quench dynamics. Section~\ref{sec:conclusions} summarizes the paper and discusses the outlook for further studies. We also include five appendices with extended results and technical details of our study.

\section{Framework and methods}
\label{sec:model}

We study an ultradilute system of $N$ 2D bosons with coordinates $\{\vb{r}_i =(r_i,\phi_i) \}$ and a mass $M$ in a trap with the Hamiltonian
\begin{equation}
H=\sum_{i=1}^N\left(-\frac{\hbar^2}{2M} \nabla^2_{\vb{r}_i} +W(\vb{r}_i)\right) + \frac{1}{2}\sum_{i\neq j}^N V(\vb{r}_i-\vb{r}_j),
\label{eq:eq1}
\end{equation}
where $V$ describes short-range particle-particle interactions, and $W$ is the trapping potential; $W(\vb{r}_i)=M \omega^2 \vb{r}_i^2/2$.

In our analysis focused on the limit $N\gg 1$, we rely on the following approximation for the energy 
\begin{equation}
\frac{E_N[\psi]}{N}=\int \mathrm{d}\vb{r} \psi^*\left[-\frac{\hbar^2}{2M} \nabla^2_{\vb{r}}  +W(\vb{r})+\frac{g N}{2}|\psi|^2\right]\psi,
\label{eq:energy}
\end{equation}
where $\psi=\psi(\vb{r})$ is a normalized function ($\norm{\psi}=1$) found by minimization of $E_N$.
In what follows, we use the units with $\hbar=M=\omega=1$. Energy is then expressed in the units of $\hbar \omega$; interaction strength, $g$, in $\hbar^2/M$; length in $\sqrt{\hbar/(M\omega)}$; time and frequencies in $1/\omega$ and $\omega$, respectively.  We will also often express length in the units of the state size, {$R=\sqrt{\mel{\psi}{\vb{r}^2}{\psi}}$}, which is the only relevant length scale in the {self-bound} regime, i.e., when $\omega\to0$. 

We use the following ansatz for $g$ in the limit $N\gg 1$ that incorporates leading beyond-mean-field effects~\cite{SuchorowskiPRL2026}
\begin{equation}
g\simeq -\frac{4\pi}{\ln\left(\alpha |\psi(\vb{r})|^2/ B_2\right)},
\label{eq:g}
\end{equation}
where $B_2>0$ is a positive-valued two-body binding energy.  We use $\ln(B_2)/N$ to parametrize the interaction strength in what follows.

Following Ref.~\cite{SuchorowskiPRL2026}, we work with $\alpha=2.607$, calibrated to beyond-mean-field results for the energy of a single $s=0$ droplet~\cite{Petrov2024,SuchorowskiPRL2026}. We assume the same value for vortices, for which the binding-energy prefactor $\alpha$ remains uncertain. Note also that {if the coupling in Eq.~(\ref{eq:g}) is expressed in terms of the physical density $n(\vb{r})=N\abs{\psi(\vb{r})}^2$, it explicitly depends on the total particle number,} which motivates the use of another value of  $\alpha$ for well-separated fragments, as illustrated in Sec.~\ref{sec:droplets}. Our analysis of the vortex energies is therefore expected to be accurate only within the leading large-$N$ exponential dependence, { which is independent of the choice of $\alpha$.} 

{\it Generalized Gross-Pitaevskii equation.} Using Eq.~\eqref{eq:g} in Eq.~\eqref{eq:energy} and the equation of motion $i  \partial\psi/\partial t = \delta E[\psi]/\delta \psi^*$, we derive the gGPE~\cite{SuchorowskiPRL2026}
\begin{equation}
    i  \pdv{\psi}{t} = \qty[ -\frac{1}{2} \nabla^2_{\vb{r}}  + W(\vb{r})  +  G  N \abs{\psi}^2]\psi,
    \label{eq:GPE}
\end{equation}
where $G=g + g^2/(8 \pi)$~\footnote {{The second term proportional to $g^2$ comes directly from $\delta g/\delta \psi^*$, and although it is subleading, keeping this term is necessary to conserve the energy defined in Eq.~\eqref{eq:energy}.}} The constant coupling $G=G_0$ recovers the standard GPE for which, in free space, the nodeless axisymmetric vortex with winding number $s$ exists as the stationary solution only at the critical coupling $G_0 N= g_{\rm c}(s)$, where it forms a scale-invariant Townes vortex~\cite{CarrPRL2006}. For stronger attractions $G_0 N < g_{\rm c}(s)$, the state undergoes critical collapse, both in free space and in the harmonic trap. We refer to $g_{\rm c}(s)$ as the constant-coupling collapse threshold, and explain its importance in Sec.~\ref{sec:vortex}.

\textit{Numerical methods.} The numerical methods used to obtain stationary states, excitation spectra, and real-time dynamics, together with their convergence criteria and accuracy checks, are described in Appendix~\ref{app:numerics}.

\begin{table}
    \centering
    \begin{tabular}{|c|c|c|c|c|} 
    \hline
        \textit{s}  &  $\mathcal{G}_s$ &  $g_{\rm c}(s)$ & {crossover} point $4\pi/\mathcal{G}_s$ \\ \hline
         0  & -5.8504 & -5.8505 & -2.1479 \\ \hline
         1  & -24.1515 & -24.1488 & -0.5203 \\ \hline
         2  & -44.8752 & -44.8754  & -0.2800 \\ \hline
         3  & -66.1985 & -66.2110 & -0.1898 \\ \hline
         4  & -87.7236 & -87.7513 & -0.1433 \\ \hline
    \end{tabular}
    \caption{Axisymmetric vortex branches: critical coupling parameters $\mathcal{G}_s$ from the fit to numerical energy, critical coupling values $g_{\rm c}(s)$, and the estimated $\mathcal{G}_s$-based harmonic-to-self-bound regime crossover interaction strength. }
    \label{tab:ground_state_table}
\end{table}

\begin{figure}[t]
 \includegraphics[width=0.48\textwidth]{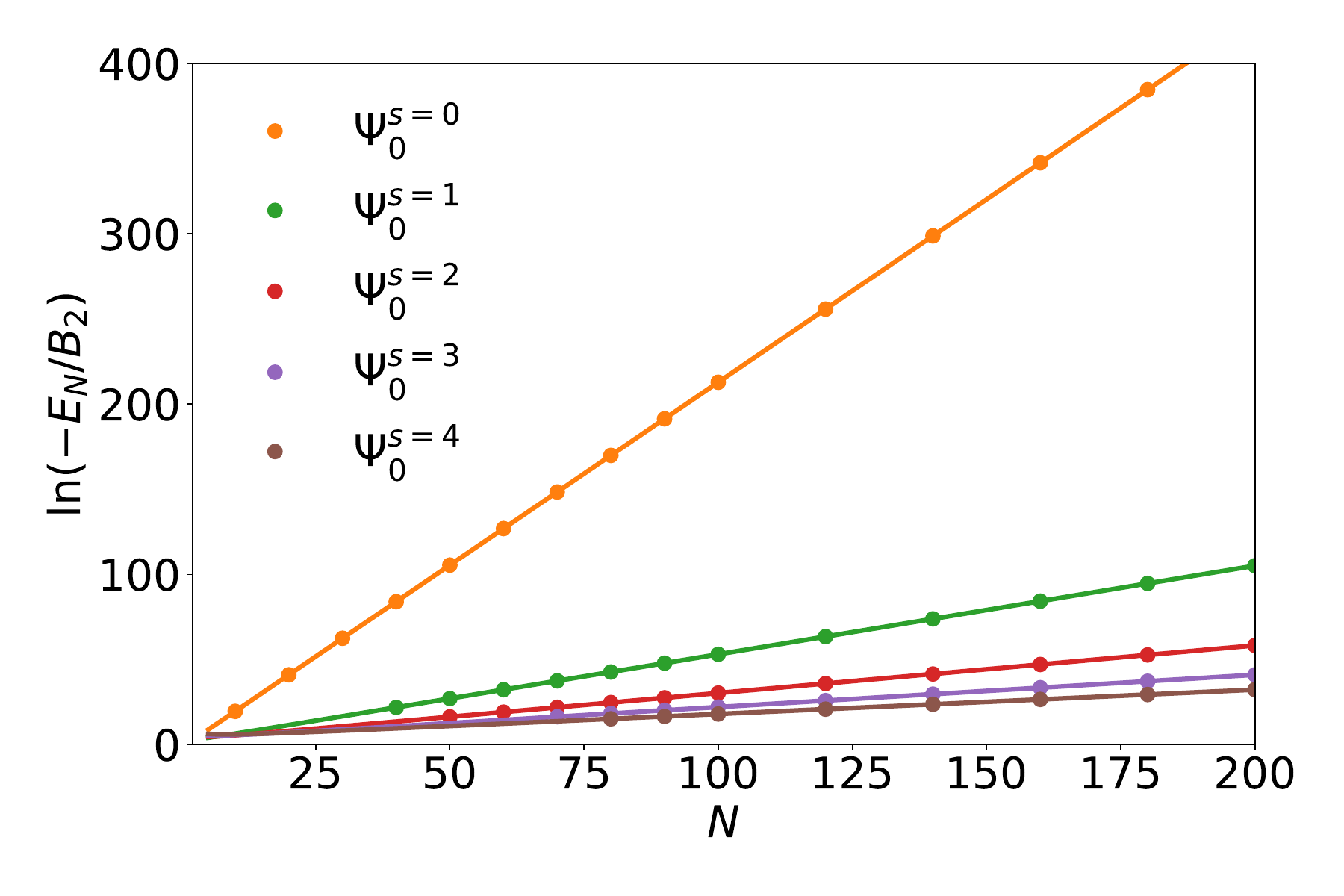}
 \caption{Vortex state energies $E_N/B_2$ as a function of number of bosons $N$ in the strong interaction limit. Because of the exponential dependence on $N$ and the negative values, we show $\ln(-E_N/B_2)$. Dots denote the numerically obtained energies, and lines show $E_N=-B_2 \exp(-4\pi N/\mathcal{G}_s)$ with fitted $\mathcal{G}_s$.}
    \label{fig:fig2_vortex_tower}
\end{figure}

\begin{figure*}[t]
  \includegraphics[width=0.98\textwidth]{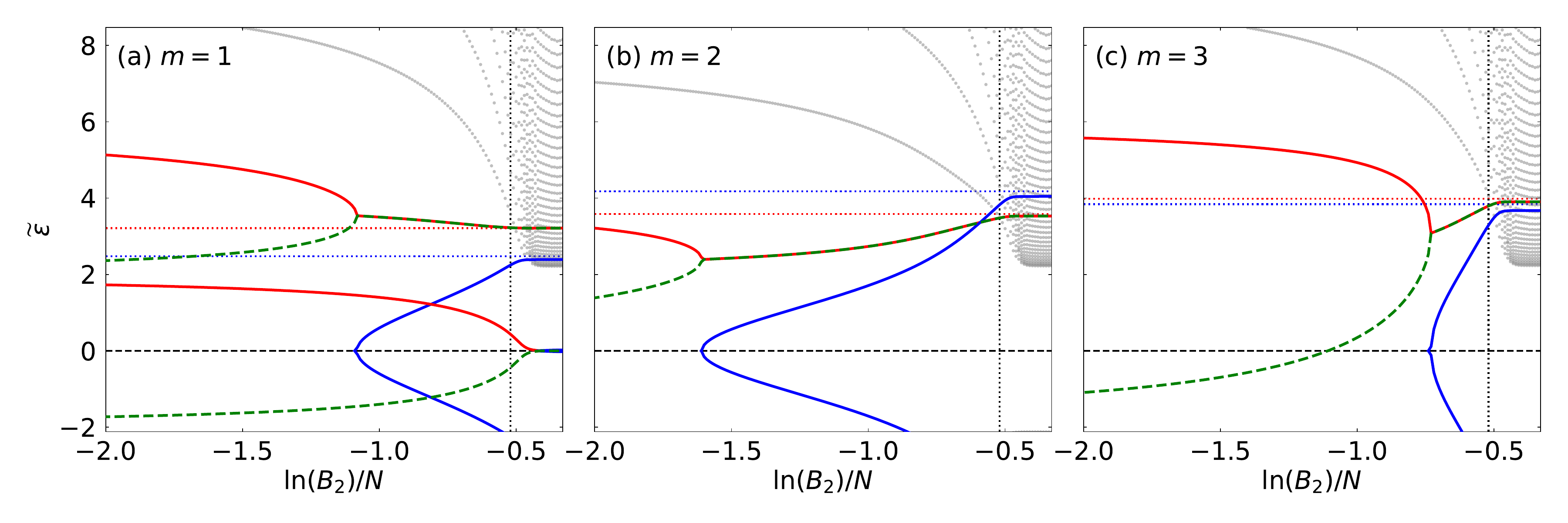}
 \caption{Vortex state renormalised BdG spectra $\tilde \varepsilon$ for $N=50$ as a function of interaction strength $\ln(B_2)/N$ in (a) $m=1$, (b)  $m=2$ (c)  $m=3$ channels. The red curves show relevant {real eigenfrequencies associated with modes of positive Bogoliubov norm} ($\kappa>0$) and the real part of the complex eigenfrequencies. The dashed green lines show the negative-norm ($\kappa<0$) counterpart of these modes that collide with the positive branch. The blue curves show the imaginary part of the complex eigenfrequencies. The gray dots show higher real positive-norm energies that are not involved in the instability processes. The dotted horizontal red and blue lines show the real and imaginary parts of Townes free-space frequencies, respectively. The small discrepancy between dotted and solid curves arises from finite-size effects, as we use $N=50$ in these calculations. }
    \label{fig:fig3_BdG}
\end{figure*}

\section{Vortex states}
\label{sec:vortex}

In this section, we analyze the gGPE with the coupling $g$ from Eq.~(\ref{eq:g}). We show that vortex states that solve the gGPE exist for any value of $B_2$, including the parameter regime beyond the constant-coupling collapse threshold. Then, we investigate the stability of the $s=1$ vortex state.

\textit{Vortex states.} First, we show that the eigenstates of Eq.~\eqref{eq:GPE} include the family of stationary vortex-state solutions even in the strongly interacting limit. For this purpose, we analyze nodeless, axisymmetric solutions of Eq.~\eqref{eq:GPE} in the form $\psi_s=f_s(r)e^{is\phi}$. We numerically obtain the radial stationary wavefunction by the imaginary-time evolution of the restricted radial equation at fixed mean angular momentum per particle $\ev{L_z}/N  = s$; see App.~\ref{app:radius} for more details.

We find the solutions for $s=0-4$ in the strong-interaction limit $\ln(B_2)/N \to 0$, where the harmonic trap is negligible (see below). In this limit, the absolute value of the system's energy increases exponentially with the system size $N$ as $E_N=-B_2 \exp(-4\pi N/\mathcal{G}_s)$~\cite{HammerPRL2004,Petrov2024,frank2026}. We find $\mathcal{G}_s$ for each $s$ by fitting to the numerically obtained energies (see Fig.~\ref{fig:fig2_vortex_tower}, Tab.~\ref{tab:ground_state_table}, and App.~\ref{app:radius}). For the fit, we assume the form $\ln(-E_N/B_2)=a_sN+b_s+c_s \frac{1}{N}$, where the coefficients $b_s$ and $c_s$ depend on the choice of $\alpha$, and hence are model-dependent, and we do not interpret them as physical finite-size corrections. Reference~\cite{Petrov2024} conjectures a term in this expansion proportional to $N^{-1/2}$ originating from the quantization of the breathing mode. We note that our method does not capture this term. Therefore, we present only the results determined by $a_s$ in Tab.~\ref{tab:ground_state_table}, which produce the universal large-$N$ dependence. 

 The value of $\mathcal{G}_s$ follows from the constant critical interaction strength~\cite{SuchorowskiPRL2026}, which defines the stability points of the standard GPE. In particular, $\mathcal{G}_s=g_{\rm c}(s)$, {where the values of $g_{\rm c}(s)$ can be calculated from the Townes soliton profiles~\cite{bakkalihassani2022,Weinstein1983, Chiao1964, Carr2008,FibichPRA2008}.  We checked that our $\mathcal{G}_s$ agree with the known values of $g_{\rm c}$~\cite{FibichPRA2008} and with our independent shooting-method calculations (see App.~\ref{app:radius}). The comparison between $\mathcal{G}_s$ and the values of $g_{\rm c}(s)$ is shown in Tab.~\ref{tab:ground_state_table}. } These values also provide a natural way to define a strongly interacting limit in the trapped geometry~\cite{Tononi2024,Brauneis2024,SuchorowskiPRL2026}. For $\ln (B_2)/N<4\pi/\mathcal{G}_s$, the properties of the vortex are mainly determined by the trap, {whereas for $\ln (B_2)/N>4\pi/\mathcal{G}_s$ self-binding becomes dominant. The crossover is smooth, and the trap becomes negligible in the asymptotic strong-interaction limit $\ln (B_2)/N \to 0^{-}$.}

\textit{Linear stability of the $s=1$ vortex states.}  
To study the stability of the vortex state with $s=1$, we assume the perturbation of the stationary state $\psi_0$ in the form
\begin{equation}
 \psi=e^{-i\mu t}[\psi_0+\delta\psi], \qquad
 \delta\psi=u(\mathbf r)e^{-i\varepsilon t}
                 +v^*(\mathbf r)e^{i\varepsilon^*t},
 \label{eq:app_bdg_perturbation}
\end{equation}
\begin{equation}
 u(\mathbf r)=u_{m}(r)e^{i(s+m)\phi},\qquad
 v(\mathbf r)=v_{m}(r)e^{i(m-s)\phi},
 \label{eq:bdg_radial_ansatz}
\end{equation}
with norm $\kappa=\int \dd^2 \vb{r} (\abs{u}^2-\abs{v}^2)$, and perform Bogoliubov de Gennes (BdG) linearization to investigate the excitation spectrum of the system~\cite{Castin2001,SaitoPRA2004}. For an axisymmetric vortex background, the excitations separate cleanly into $m$ angular-momentum channels containing $l=s \pm m$ harmonics.

Figure~\ref{fig:fig3_BdG} shows that the BdG spectrum remains real for weak interaction: the vortex state remains dynamically stable in all $m$-channels. The first instability emerges at $\ln (B_2)/N = -1.61$ for the $m=2$ channel. {At the threshold, two real eigenfrequencies belonging to modes with opposite signs of the Bogoliubov norm become equal. This degeneracy is called a Krein collision. After the threshold, the frequencies form a complex-conjugate pair, signaling dynamical instability. The corresponding complex modes have zero quadratic excitation energy with respect to the co-rotating-frame energy functional; see App.~\ref{app:collision} and Refs.~\cite{SkryabinPRA2000,MeerNonlinearity1990} for details.} We also see the emergence of the instability modes in the $m=1$ channel at $\ln (B_2)/N = -1.08$ and the $m=3$ channel at $\ln (B_2)/N=-0.73$. The $m=0$ and $m\geq4$ channels remain dynamically stable. 

In parameter regimes where the BdG spectrum remains real, the density of the system changes weakly. Therefore, in these regimes, we can approximate the density-dependent coupling strength as a constant $G_0 \simeq \frac{4\pi}{\ln (B_2)}$. By repeating the analysis with this $G_0$, we obtain instability emergence points as in the standard GPE predictions~\cite{SaitoPRA2004,MihalachePRA2006}, which agree well (within $1-2\%$ for the considered value of $N$) with our results for gGPE. We conclude that beyond-mean-field effects {leave the instability characteristics nearly unchanged} in the weak and intermediate interaction-strength regimes. 

{\it Timescales for the instability.} 
We observe that the natural unit for analyzing the instability is given by 
\begin{equation}
  \widetilde\varepsilon= R^2 \varepsilon.
 \label{eq:townes_units}
\end{equation}
These units are especially convenient in the strongly interacting limit ($\ln(B_2)/N\to0$), which is universal in the sense that $\widetilde\varepsilon$ is  independent of $N$ and $B_2$.
This universal number can be calculated directly using the free-space Townes vortex BdG spectrum which has complex modes for the $m=2$ channel with $\tilde \varepsilon = 3.58466\pm4.17578i$, $m=1$: $\tilde \varepsilon =3.21456\pm2.47663i$ and $m=3$: $\tilde \varepsilon=3.98461\pm3.8423i$~\cite{Pego2002Spectrally, BanerjeePRL2025}. 
The comparison between spectra in harmonic and rescaled units, and details of the BdG formalism, can be found in App.~\ref{app:bdg}.

\section{Low-lying states beyond vortex instability}
\label{sec:droplets}

The observed instability implies the existence of low-lying states, which we analyze in this section. 
 To investigate these states with $\ev{L_z}/N=1$ we use imaginary-time evolution with the full 2D gGPE~\eqref{eq:GPE} in the rotating reference frame, which we define via the ansatz: $\psi(r,\phi,t) = e^{-i \mu t } \psi_{\rm rot} (r,\phi-\Omega t)$, where $\Omega$ is the Lagrange multiplier associated with the rotation of the reference frame, see App.~\ref{app:bdg} for more details.

\begin{figure*}[t]
  \includegraphics[width=0.98\textwidth]{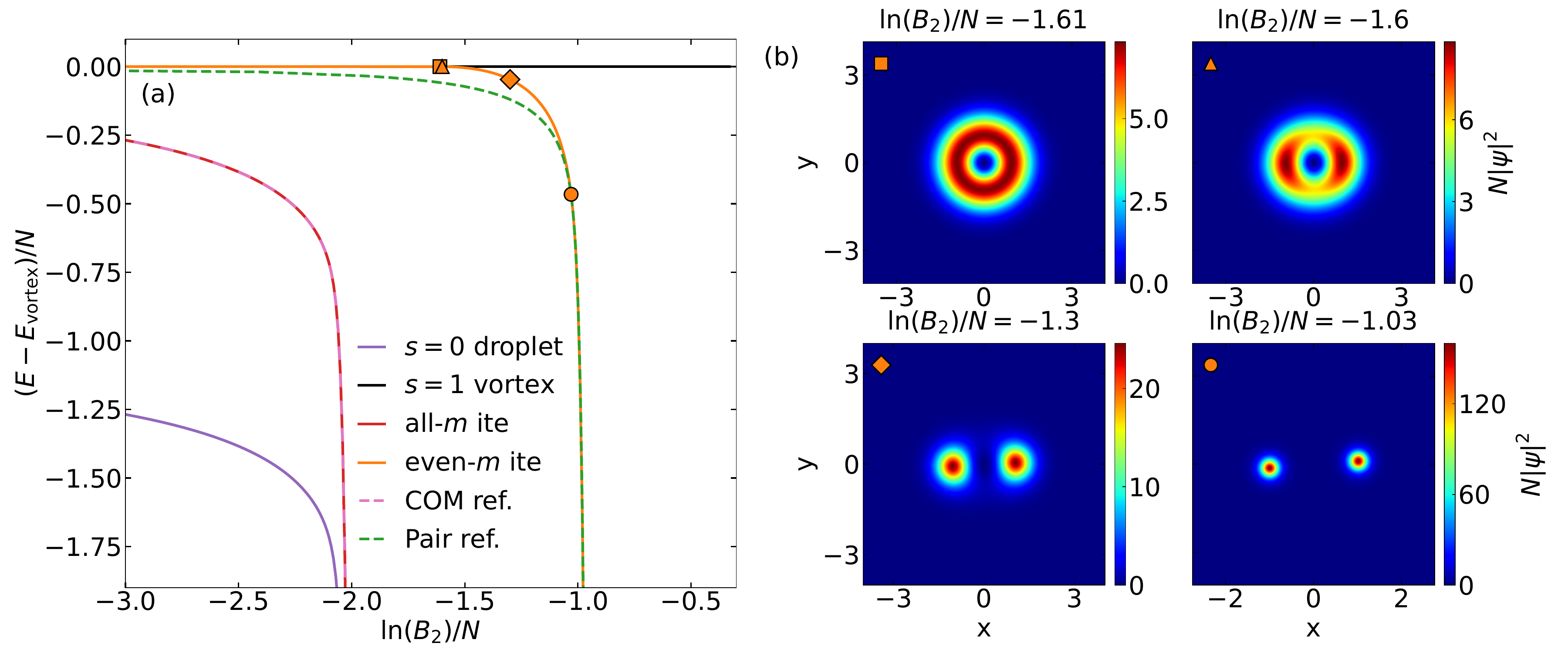}
 \caption{(a) Energy relative to the vortex state energy $E-E_{\rm vortex}$ for $N=50$. The red solid curve shows the unrestricted imaginary-time evolution result (all-$m$ ite; `ite' stands for imaginary-time evolution), and the orange solid curve shows the antisymmetry-restricted calculation (even-$m$ ite). The pink dashed line shows the reference energy of the total ground-state rotating droplet. The green dashed line shows the reference energy of the rotating pair of the total ground-state droplets. The purple solid line shows the energy of the total ground-state stationary droplet. The black line shows the vortex energy. (b) Resulting densities $N\abs{\psi}^2$ of the restricted imaginary time evolution for $N=50$. The orange markers in the top-left corner show the symbols with which the given interaction strength is marked on panel (a).}
    \label{fig:fig4_energy_spectrum}
\end{figure*}

\textit{Thermodynamic instability of the vortex state.} 
First, we find that the lowest-energy solution for any attractive interaction is the $m=1$-dominated state of the single rotating droplet, representing center-of-mass (COM) rotation~\cite{Wilkin1998PRL,PethickPRA2000, CollinPRA2005}. In a non-interacting system, such a state is degenerate with the vortex state, but small attractive interactions decrease its energy with respect to the vortex state energy; see Fig.~\ref{fig:fig4_energy_spectrum}(a). This energy is perfectly reconstructed by
\begin{equation}
     E_{\rm COM}^{\rm ref}(N,B_2) =  E_0(N,B_2)+N,
\end{equation}
where $E_0(N,B_2)$ is the total ground-state energy of $s=0$ droplet~\cite{SuchorowskiPRL2026}. The last term $N$ comes from a rigid-body rotation energy in a harmonic trap $N \hbar \omega$, which is necessary to get the correct value of the total angular momentum.   The existence of the lower energy branch with $ E_{\rm COM}^{\rm ref}(N,B_2)$ establishes the energetic instability of the vortex state, even in the dynamically stable regime~\cite{Castin2001}. This state cannot be populated dynamically because in an ideal harmonic trap, the COM dynamics decouples from the internal dynamics (see, e.g.,~\cite{Armstrong2011}). Anharmonicity can enhance the instability of the $m=1$ complex BdG mode, i.e., it can emerge at weaker interactions than $m=2$ mode~\footnote{We verify this claim by solving standard GPE with constant coupling and associated BdG problem in Gaussian potential with varying anharmonicity}. 

\begin{figure}[t]
  \includegraphics[width=0.48\textwidth]{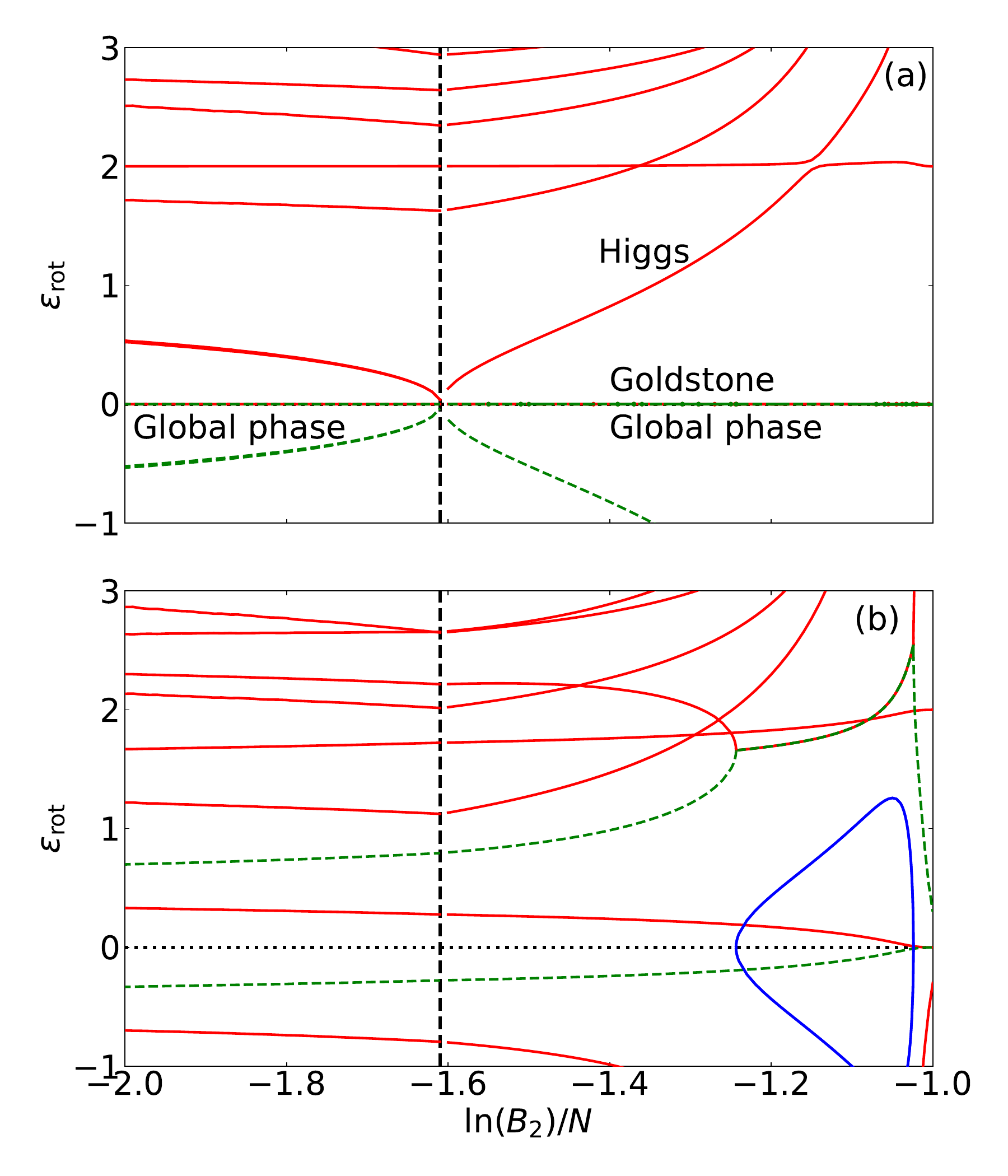}
 \caption{Rotating-frame BdG spectra $\varepsilon_{\rm rot}$ in harmonic units of the antisymmetry-constrained deformed background for $N=50$. (a) Odd angular harmonics (even-$m$), preserving the antisymmetry sector. (b) Even harmonics (odd-$m$), breaking the antisymmetry sector. Red solid and green dashed lines show real frequencies corresponding {to Bogoliubov excitations with positive and negative norm, respectively. Blue curves show imaginary parts of complex frequencies.}}
    \label{fig:fig5_BdG_modulated}
\end{figure}
%%%%%%%%%%%%%%%%%%%%%%%%%%%%%%%%%%%%
\textit{Antisymmetric modulated state.} 
To investigate the dynamical instability, we focus on the $m=2$ channel, which has the earliest instability onset and the highest growth rate, associated with the largest values of $\operatorname{Im}(\varepsilon)$. For this reason, we investigate the antisymmetric modulations by imaginary-time propagation with enforced $\psi_{\mathrm{rot}}(r,\phi+\pi)=-\psi_{\mathrm{rot}}(r,\phi)$ boundary conditions.   This restriction allows only for odd-$l$ harmonics, equivalent to even-$m$ perturbations of the vortex state (recall that $l=s\pm m$).

With imposed antisymmetry, the state converges to the vortex state for interactions weaker than $\ln (B_2)/N \leq -1.61$, consistent with the BdG results. For stronger interactions, we observe azimuthally modulated rotating states~\cite{DesyatnikovPRL2005,SaitoPRA2004,LashkinPRA2008}, in the form of a twofold deformation of the vortex density and the formation of the two balanced rotating droplets. The densities are shown in Fig.~\ref{fig:fig4_energy_spectrum}(b). When droplets are well separated for $\ln (B_2)/N \gtrsim -1.03$, the energy of the state can be accurately approximated by the energy of two rotating $N/2$ total ground-state $s=0$ droplets
\begin{equation}
     E_{\rm pair}^{\rm ref}(N,B_2) =  2  \widetilde E_0(N/2,B_2)+N, 
     \label{eq:Epair}
\end{equation}
where $\widetilde E_0(N_i,B_2) = E_0(N_i,\frac{N}{N_i} B_2)$~\footnote{The interactions are determined by $\ln[\alpha n/(NB_2)]$, where $n=N\abs{\psi}^2$ is the physical density. For a fragmented state, this overestimates the interaction strength because we chose $\alpha$ for a specific density.  This doubles the total energy of a fragmented state, and the crossover point shifts by $\Delta \ln(B_2)/N=\delta_i/N$. Both effects are subleading in the limit $N\to\infty$. Anyway, to correctly compare this fragmented state energy, we adjust the energies $E_0$ by rescaling $\frac{N}{N_i} B_2$.}.   Note that Eq.~\eqref{eq:Epair} always leads to energies lower than those of the vortex state. However, it can describe the real state only in the limit of strong interactions because it ignores the overlap and relative phase of the weakly interacting system.

\textit{Stability of the modulated state and droplet pair.}
Here, we solve the BdG problem for the `antisymmetric modulated state' discussed above, to establish its dynamical stability. The problem separates into odd-$l$ perturbations preserving the background antisymmetry (even-$m$) and even-$l$ perturbations breaking it (odd-$m$) sectors.

In Fig.~\ref{fig:fig5_BdG_modulated}(a), we show that there is no emerging complex mode in the antisymmetry-preserving sector~\cite{SaitoPRA2004}.  Instead, at $\ln (B_2)/N=-1.61$, we observe the emergence of two real excitation modes. We examine the Bogoliubov eigenfunctions $u$ and $v$ to identify the character of these excitations. The first mode is the zero-energy Goldstone mode~\cite{SaitoPRA2004} representing the change in the modulation orientation, which appears alongside the trivial global-phase zero mode present before the collision. The second is the finite-energy Higgs mode~\cite{HertkornPRL2019, KavoulakisJoPB2026} representing oscillations of the modulation amplitudes. The shown excitation energies $\varepsilon_{\rm rot}$ are shifted by the rotating frame~\footnote{The left-hand side of the spectrum for $\ln (B_2)/N<-1.61$ can be directly mapped into the vortex-state BdG spectrum by $\varepsilon_{{\rm lab},m} = \varepsilon_{{\rm rot},m} + \hbar m \Omega$, but such mapping for stronger interaction, where the deformation of the background is present, each $m$ component of the eigenmode would acquire a different shift. For this reason, we show only the rotating-frame results, in which the collision of the positive- and negative-norm excitations appears at $\varepsilon_{\rm rot}=0$.}. 

In the sector that breaks the antisymmetry, see Fig.~\ref{fig:fig5_BdG_modulated}(b), the system is unstable between $\ln (B_2)/N =-1.24$ and $\ln (B_2)/N=-1.03$. These predominantly $m=1$ symmetry-breaking excitations can lead to a population imbalance between the two modulation peaks. The unbalanced droplet pair and by extension, the uneven modulation should have lower energy than the balanced pair due to the total ground-state estimate
\begin{equation}
\begin{aligned}
2\widetilde E_0\qty(\frac{N}{2},B_2)
> &\widetilde E_0\qty(\frac{N}{2}-\delta N,B_2)\\
& + \widetilde E_0\qty(\frac{N}{2}+\delta N,B_2).
\label{eq:imbalance}
\end{aligned}
\end{equation}
where $0<\delta N \leq N/2$ is the imbalance in droplet population,; see Fig.~\ref{fig:fig10_energy_pairs} in the Appendix for comparison for different droplet pairs.  Because the COM motion is decoupled, the uneven density distribution must be compensated by the position and shape of the deformations.

Note that Eq.~(\ref{eq:imbalance}) shows that an imbalance is energetically favored, but it does not, by itself, determine where the dynamical instability occurs.
This explains why the instability disappears at $\ln (B_2)/N=-1.03$, where the overlap between the two modulations decreases, and the system approaches two weakly coupled, internally stable $s=0$ droplets; see Fig.~\ref{fig:fig4_energy_spectrum}.
Indeed, the decreasing overlap suppresses coherent particle exchange, while the relative $\pi$ phase between droplets, enforced by antisymmetry, is consistent with a dynamically stable balanced configuration in a bosonic Josephson-junction description~\cite{RaghavanPRA1999}.

\section{Quench dynamics}
\label{sec:dynamics}
\begin{figure}[t]
 \includegraphics[width=0.48\textwidth]{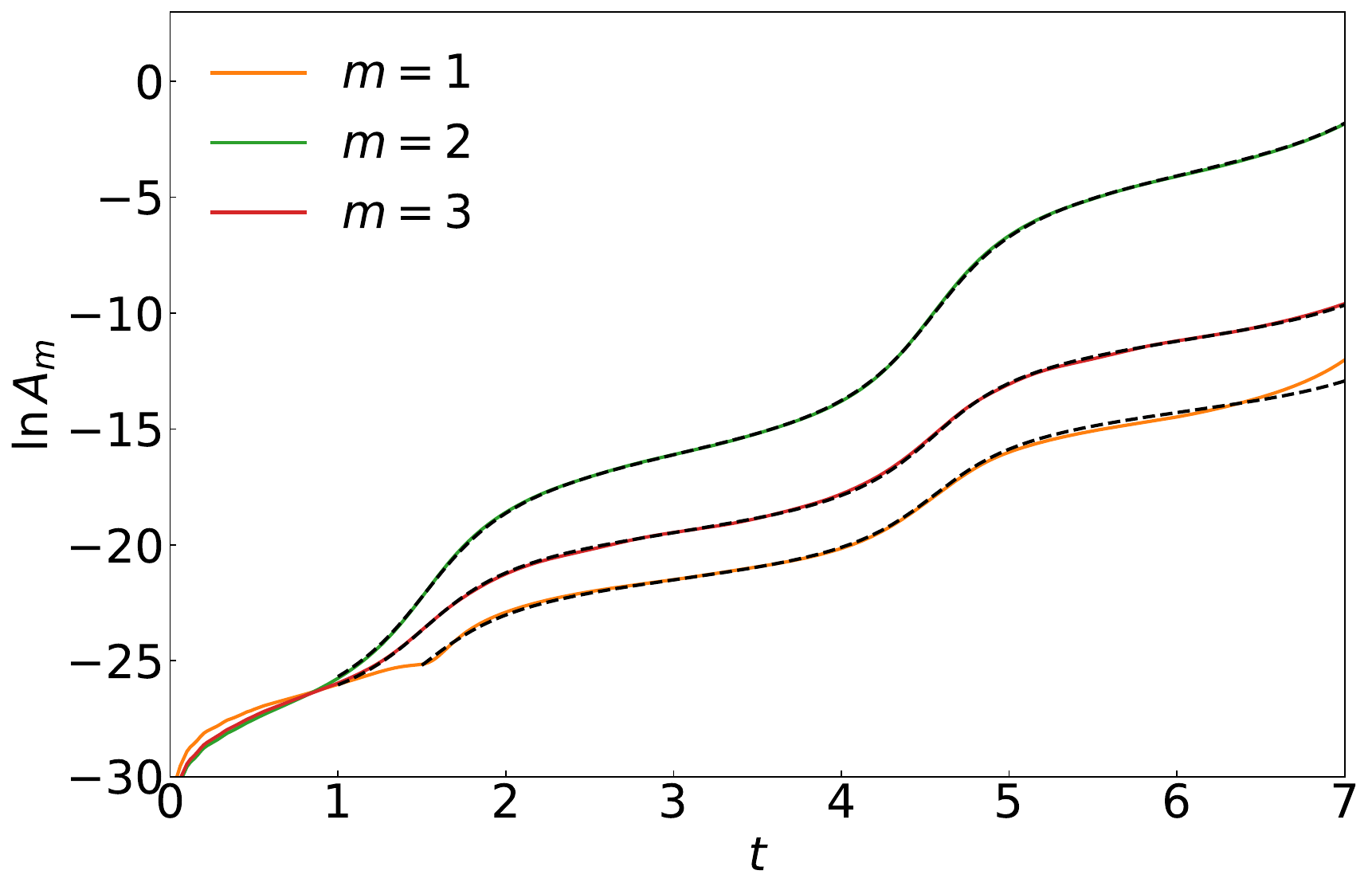}
 \caption{Angular-channel amplitudes $A_m$ for $N=50$ and $\ln (B_2)/N=-0.6$. Dashed black curves show fits used to extract the growth rates.
 }
    \label{fig:fig6_dynamics}
\end{figure}

The experimental preparation of the stationary vortex state in the dynamically unstable regime appears to be challenging. Therefore, to measure the instability rates studied here, we suggest first preparing the vortex state in a repulsive or non-interacting regime, then suddenly changing the interaction strength to the attractive regime~\cite{Chen2021,BakkaliHassani2021,BanerjeePRL2025}. To illustrate the corresponding quench dynamics, we consider the initial state of a non-interacting harmonic vortex evolved under the interacting gGPE with $\ln (B_2)/N=-0.6$ and $N=50$.

In Fig.~\ref{fig:fig6_dynamics}, we show the evolution of the azimuthal perturbation amplitudes. To connect the dynamics to the BdG analysis, we combine the populations of the two harmonics $l=s\pm m$ belonging to each perturbation channel $m$. By adding the square roots of their populations, we obtain a measure that can be used to extract the BdG-like growth rates
\begin{equation}
 A_{m}(t)=\sqrt{2\pi} \qty(\sqrt{p_{s+m}(t)}+\sqrt{p_{s-m}(t)} ),
 \label{eq:channel_populations}
\end{equation}
for $m\geq1$ and $A_0(t)=\sqrt{2 \pi p_s(t)}$, where $p_l$ are angular momentum channels populations, see App.~\ref{app:channels}; $A_{m \geq1}$ measures the growth of the perturbation sideband, while $A_0$ represents the amplitude of the original vortex harmonic.

In the case of the dynamical breakdown of the stationary vortex state, we expect that $A_m \propto e^{\gamma t}$ with $\gamma =\abs{\operatorname{Im} \tilde \varepsilon} /R_0^2$, where $R_0^2$ is the equilibrium size of the stationary vortex at a given interaction. Figure~\ref{fig:fig6_dynamics} shows that this naive prescription does not describe quench dynamics, where the growth rate oscillates with the vortex state's breathing. 

To isolate the BdG predictions, we note that for a scale-invariant, constant-coupling 2D GPE the Pitaevskii-Rosch symmetry~\cite{Pitaevskii1997} 
implies that if we rescale the system size by $R(t)$ and redefine time as $\tau=\int \mathrm{d}t/R^2(t)$, the breathing system becomes stationary, as in a non-interacting regime~\cite{Arnold1998}. The microscopic interactions necessarily break this symmetry. Unlike in 1D and 3D (see, e.g.,~\cite{Ebert2016,Gharashi2016}), however, the coupling in 2D runs only logarithmically, so that during a breathing cycle the effective coupling changes noticeably only for large breathing amplitudes.
This suggests that the following equation for $\ln A_m(t)$ is accurate for weak interactions
\begin{equation}
    \dv{\ln A_m(t)}{t} = \frac{C_m}{R^2(t)}.
    \label{eq:lnAM}
\end{equation}
Here, the breathing dynamics hidden in $R(t)$ (we calculate it numerically) is separated from the vortex breakdown determined by $C_m$. We determine $C_m$ by fitting to the numerical data; see Fig.~\ref{fig:fig6_dynamics}.
We observe that $C_m\simeq \abs{\mathrm{Im} \tilde \varepsilon}$,  demonstrating that the BdG prediction for the growth rate can be  indeed extracted from quench dynamics~\footnote{This conclusion relies on the observation that the rescaled vortex profile depends only weakly on the interaction strength (see App.~\ref{app:radius}). The quenched state then remains close to the stationary vortex after rescaling, so the linear growth rates $\mathrm{Im}\,\tilde\varepsilon$ apply.}. For interactions $\ln(B_2)/N>-0.5$, the growth rates are expected to approach the universal limit given by the Townes soliton free-space BdG eigenvalues. Extracting them is, however, more challenging because Eq.~(\ref{eq:lnAM}) becomes less accurate as the large oscillation amplitudes during the corresponding breathing dynamics break the Pitaevskii-Rosch symmetry (cf.~\cite{SuchorowskiPRL2026}). 

The fitted values $C_m$ compared with $\operatorname{Im} \tilde \varepsilon$ are shown in Tab.~\ref{tab:quench_C_vs_bdg_m06}. The results for other interaction strengths are shown in App.~\ref{app:channels}.

\begin{table}[t]
\centering
\setlength{\tabcolsep}{4pt}
\renewcommand{\arraystretch}{1.0}
\begin{tabular}{rccc}
\hline
$m$ & $C_m$ & $|\operatorname{Im}\tilde\varepsilon|$
& $C_m/|\operatorname{Im}\tilde\varepsilon|$ \\
\hline
2 & 3.482620 & 3.307386 & 1.053 \\
1 & 2.089760 & 1.925289 & 1.085 \\
3 & 2.390480 & 2.327835 & 1.027 \\
\hline
\end{tabular}
\caption{Fitted quench coefficients compared with the stationary BdG reference for $\ln(B_2)/N=-0.6$ and $N=50$.}
\label{tab:quench_C_vs_bdg_m06}
\end{table}

\begin{figure*}[t]
 \includegraphics[width=0.98\textwidth]{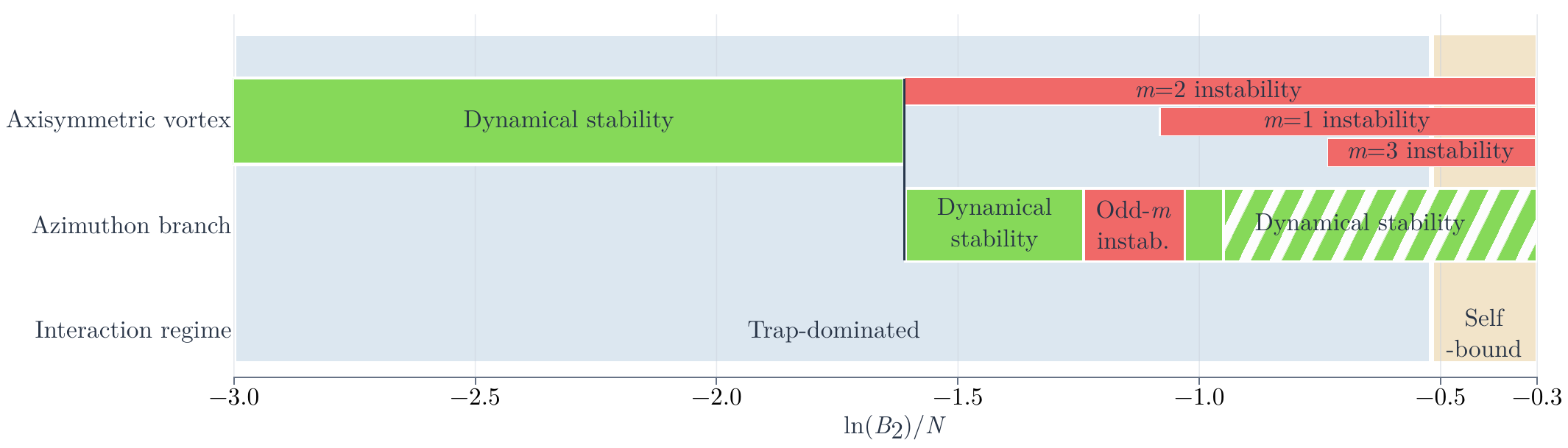}
 \caption{The map of the dynamical stability regions of the axisymmetric stationary $s=1$ vortex state (cf. Fig.~\ref{fig:fig3_BdG}) and the even-$m$ modulated azimuthon branch (cf. Fig.~\ref{fig:fig5_BdG_modulated}) with the interaction regimes relevant for the vortex branch marked (cf. Tab.~\ref{tab:ground_state_table}.). The horizontal axis shows the interaction strength $\ln (B_2)/N$. The striped pattern in the azimuthon branch for $\ln (B_2)/N>-0.95$ indicates the implied stability of two well-separated droplets, which we did not verify numerically. 
 }
    \label{fig:fig7_summary}
\end{figure*}

\section{Conclusions}
\label{sec:conclusions}

We have shown that beyond-mean-field effects in an attractive two-dimensional Bose gas {regularize collapse and support finite-size vortex states, whose decay is driven by azimuthal dynamical instabilities}, see Fig.~\ref{fig:fig7_summary}. The vortex is dynamically unstable for $\ln(B_2)/N>-1.61$  toward a twofold modulated state that turns into a rotating droplet pair; this pair is unstable to population imbalance only in a finite window, $-1.24 < \ln(B_2)/N < -1.03$, where the two density peaks still overlap. In quench dynamics, azimuthal perturbations grow at the Bogoliubov rates of the stationary vortex once time is rescaled by the instantaneous vortex size, $\int dt/R^2(t)$. Because this rescaled growth rate is expected to approach universal Townes-vortex values in the self-bound regime, it offers a route to observing two-dimensional universality in the vortex breakup, provided the vortex size and its azimuthal modulation are measured simultaneously.
 
A natural next step is to improve the model by constructing an energy functional in which the local healing length is determined self-consistently from the running coupling and the local physical density, rather than fixed by the length scale of the $s=0$ droplet. This would allow the internal binding of well-separated droplets to be described independently of the total particle number, and would test whether the $\alpha$ calibrated for the ground state also applies to vortices.

\section*{Acknowledgments}
We thank Hans-Werner Hammer for many insightful discussions on universal droplets in two-dimensional attractive Bose gases.
M. S. and M. T. acknowledge the project ``Ultracold polar molecules for quantum technologies" (FENG.02.02-IP.05-0059/24) carried out within the First Team programme of the Foundation for Polish Science co-financed by the European Union under the European Funds for Smart Economy 2021-2027 (FENG) for financial support and Poland’s high-performance computing infrastructure PLGrid (HPC Center: ACK Cyfronet AGH) for providing computer facilities and support (computational grant no. PLG/2025/018938). M. S. acknowledges support from the National Science Centre, Poland (grant No. 2023/49/N/ST2/03820). A. G. V. acknowledges support from the Novo Nordisk Foundation (grant reference number NNF25OC0102659). \\
\textit{AI usage disclaimer.} No generative AI was used to draft the original manuscript. ChatGPT (OpenAI), Claude (Anthropic), and Grammarly were used to assist with text revisions, language editing, code development, plotting scripts, literature searches, and cross-checking analytical derivations. The authors take full responsibility for the final text, calculations, and conclusions. \\
\textit{Data availability.} The data that support the findings of this article and the software enabling the reproduction of the data are openly available~\cite{data_vortex_repo}.

\clearpage
\onecolumngrid

\appendix

\section{Stationary vortex states}
\label{app:radius}

For the stationary vortex state, we assume ansatz $\psi_s(r,\phi,t)=e^{-i\mu t}f_s(r)e^{is\phi}$, where $f_s$ is real. Substituting it into Eq.~\eqref{eq:GPE}, we obtain the time-independent radial GPE
\begin{equation}
\mu f_s(r)=
\left[
-\frac{1}{2}\left(
\frac{\mathrm{d}^2}{\mathrm{d}r^2}
+\frac{1}{r}\frac{\mathrm{d}}{\mathrm{d}r}
-\frac{s^2}{r^2}
\right)
+\frac{r^2}{2}
+N Gf_s^2(r)
\right]f_s(r),
\label{eq:radialGPE}
\end{equation}
with normalization $2\pi\int_0^\infty r f_s^2(r) \dd r=1$. We consider the lowest-energy $s=1$ (nodeless) solutions below. In the strongly interacting, large-$N$ limit, we expect the energy to follow the free-space Townes solution 
\begin{equation}
    E_N=-B_2 \exp(-4\pi N/\mathcal{G}_s).
\end{equation}
However, to find correct value of $\mathcal{G}_s$, we include the higher-orders terms assuming that
\begin{equation}
    \ln (-E_N/B_2) \simeq a_s N + b_s + c_s \frac{1}{N} + \dots,
\end{equation}
with $a_s = -4\pi /\mathcal{G}_s $. We define the function
\begin{equation}
    A_s (N) = a_s +\frac{1}{N} b_s +\frac{1}{N^2} c_s,
\end{equation}
and find fitted $a_s$ values which correspond to the $\lim_{\frac{1}{N} \to 0} A_s(N) = a_s$. We note that $b_s$ and $c_s$ should not be interpreted as physical finite size corrections. Our model is accurate only up to leading order $a_s$. For the fit, we use results in the strongly interacting limit $\ln (B_2)/N \to 0^{-}$. In practice, we take the strongest interaction for which we obtained a converged state, and we validate if it lies in the regime where $E_N/B_2 = \rm const$. All fitted values are shown in Tab.~\ref{tab:energy_fit_coefficients}. The need for the finite-size correction in the fit increases for higher $s$.

\begin{table}[t]
    \centering
    \begin{tabular}{|c|c c c|}
        \hline
        $s$ & $a_s$ & $b_s$ & $c_s$ \\
        \hline
        0 & 2.147947 & -1.938450 &  0.664046 \\
        1 & 0.520314 &  1.050268 &  2.381321 \\
        2 & 0.280030 &  2.294848 &  4.649113 \\
        3 & 0.189829 &  3.064590 &  7.488374 \\
        4 & 0.143250 &  3.623491 & 10.222102 \\
        \hline
    \end{tabular}
    \caption{Coefficients obtained by fitting the
    plateau-accepted energies to
    $\ln(-E_N/B_2)=a_sN+b_s+c_s/N$.
    The asymptotic coupling is
    $\mathcal{G}_s=-4\pi/a_s$.}
    \label{tab:energy_fit_coefficients}
\end{table}

The mean-square radius of the vortex state is 
\begin{equation}
R^2=2\pi \int_0^\infty r^3 f_s^2(r)\,\mathrm{d}r.
\end{equation}

\begin{figure}[h]
 \includegraphics[width=0.98\textwidth]{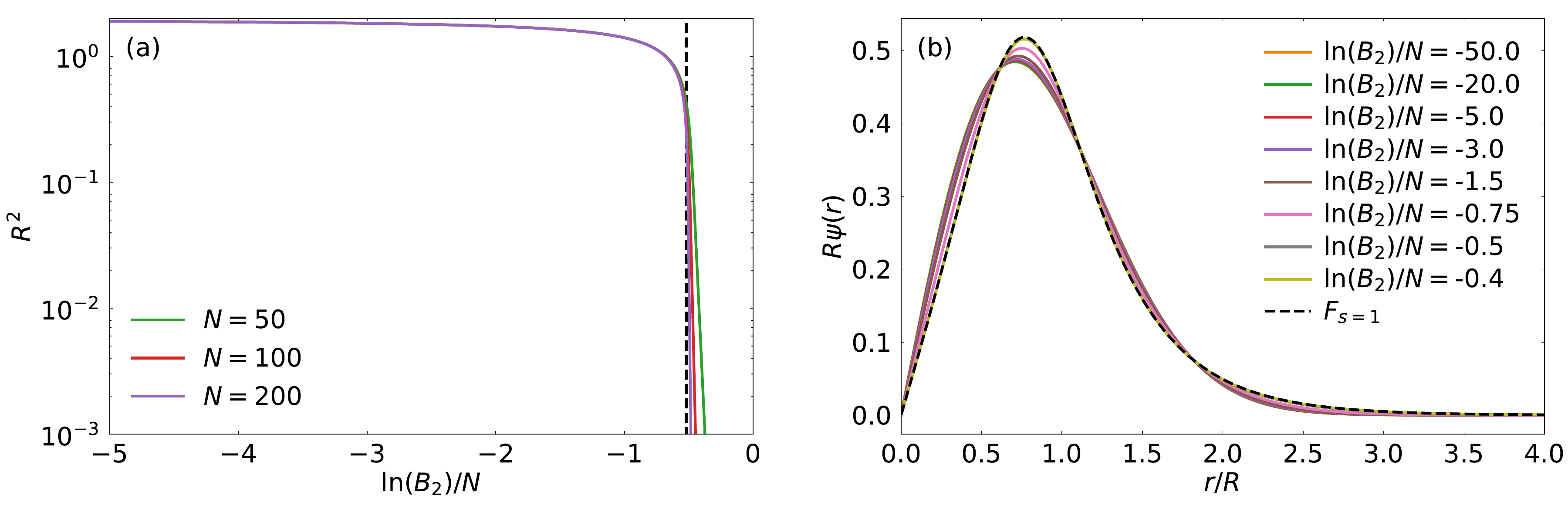}
 \caption{(a) Radii squared $R^2$ of the stationary vortices as a function of the interaction strength $\ln(B_2)/N$ for different numbers of bosons $N$ with $s=1$. The vertical black dashed line denotes the crossover between the harmonic and self-bound regimes $\ln(B_2)/N=-0.52$. (b) Renormalized wave function $R\psi$ for different interaction strength $\ln (B_2)/N$ with $N=50$. Dashed black curve denotes the normalized Townes profile $(2\pi C_s)^{-1/2} F_{s}(r/R) $. }
    \label{fig:fig8_density}
\end{figure}

In the strong interaction limit, we can directly compare the results to the Townes soliton solution of the GPE with a constant critical interaction value $NG_0=g_{\rm c}(s)$. For arbitrary angular momentum, the solutions are given by the function $F_s(\rho)$, which fulfills the equation
\begin{equation}
    F_s''+\rho^{-1}F_s'-s^2\rho^{-2}F_s-F_s+F_s^3=0,
    \label{eq:Townes}
\end{equation}
which leads to a scale-invariant wavefunction
\begin{equation}
 \psi_s(r,\phi)=\frac{F_s(r/R_{\rm T})e^{is\phi}}
 {R_{\rm T}\sqrt{2\pi C_s}},\qquad C_s=\int_0^\infty x F_s^2(x)\,\mathrm{d}x,
 \label{eq:townes_normalized}
\end{equation}
where the stationary solution exists only for $g_{\rm c}(s)=-\pi C_s$. Value of $C_s$ defines $N-$dependence of the energy as $E_N=-B_2 \exp(4 N/C_s)$. To find values of $g_{\rm c}$ presented in Tab.~\ref{tab:ground_state_table}, we solve Eq.~\eqref{eq:Townes} using the shooting method. We verify that our results agree with Ref.~\cite{FibichPRA2008}.

Figure~\ref{fig:fig8_density} shows the size and wavefunction profile of the stationary $s=1$ vortex. In the weakly interacting regime, the harmonic trap determines the vortex size. As the attraction increases, the state crosses over at $\ln (B_2)/N=-0.52$ and becomes a self-bound Townes-soliton-like vortex. Its size then depends exponentially on the number of bosons $R^2 \simeq B_2^{-1} e^{4 \pi N/\mathcal{G}_{s=1}}$. The density-dependent coupling gGPE supports finite-size stationary vortices beyond the standard mean-field collapse threshold. The rescaled radial profiles expressed in units of the vortex size approach a common Townes-like shape, as shown in Fig.~\ref{fig:fig8_density}(b).

\section{Bogoliubov--de Gennes analysis}
\label{app:bdg}

\subsection{Linearization in the rotating frame}
We use the normalized orbital $\norm{\psi}=1$ and denote normalized orbital density as $\rho(\vb{r})=|\psi(\vb{r})|^2$, and energy per particle
$e[\psi]=E_N[\psi]/N$. The time-dependent Gross-Pitaevskii equation in the rotating frame of reference is
\begin{equation}
    i\partial_t\psi(\vb{r},t)=\qty[\hat T+W(\vb{r})+Q(\rho)-\Omega L_z]\psi(\vb{r},t),
    \label{eq:app_gpe}
\end{equation}
where
\begin{align}
 T&=-\tfrac12\nabla^2,\qquad L_z=-i\partial_\phi,\\
 Q(\rho)&=N \rho G(\rho)=N \rho \left[g(\rho)+\frac{g(\rho)^2}{8\pi}\right],
 \label{eq:bdg_Q}
\end{align}
with $ d(\rho)=\ln(\alpha \rho/B_2)$ and $g(\rho)=-4\pi/d(\rho)$. The solution of Eq.~\eqref{eq:app_gpe} minimizes $E-\mu N\int \rho \,\mathrm{d}^2r-\Omega\langle L_z\rangle$, where one can adjust $\Omega$ to target a specific $\langle L_z\rangle$ value. Here $\ev{L_z}=N \mel{\psi}{ L_z}{\psi}$.
The corresponding stationary equation is
\begin{equation}
 [T+W+Q(\rho_0)-\Omega L_z]\psi_0=\mu\psi_0,
 \label{eq:bdg_stationary}
\end{equation}
where we omit the coordinates $\vb{r}$ for simplicity.
For a rotationally invariant trap, the laboratory solution is
\begin{equation}
 \psi_{\rm lab}(r,\phi,t)=e^{-i\mu t}\psi_0(r,\phi-\Omega t).
 \label{eq:bdg_lab}
\end{equation}

To establish the BdG problem in rotating coordinates, we assume a perturbed wavefunction
\begin{align}
 \psi&=e^{-i\mu t}[\psi_0+\delta\psi],\\
 \delta\psi&=u(\mathbf r)e^{-i\varepsilon t}
                 +v^*(\mathbf r)e^{i\varepsilon^*t}.
 \label{eq:bdg_perturbation}
\end{align}
The first-order variations of the density and interaction term are
\begin{align}
 \delta \rho &=\psi_0^*\delta\psi+\psi_0\delta\psi^*,\\
 \delta[Q(\rho)\psi]&=[Q(\rho_0)+\rho_0Q'(\rho_0)]\delta\psi
                      +Q'(\rho_0)\psi_0^2\delta\psi^*.
 \label{eq:bdg_variation}
\end{align}
Now, we define the BdG problem matrix as
\begin{equation}
 \mathcal L\begin{pmatrix}u\\v\end{pmatrix}
 =\varepsilon\begin{pmatrix}u\\v\end{pmatrix},\qquad
 \mathcal L=\begin{pmatrix}A&B\\-B^*&-A^*\end{pmatrix},
 \label{eq:bdg_general}
\end{equation}
where $A=(\delta\mathcal F/\delta\psi)_0-\mu-\Omega L_z$ and $B=(\delta\mathcal F/\delta\psi^*)_0$ with $\mathcal F[\psi,\psi^*]=[T+W+Q(\rho)]\psi$. This leads to 
\begin{align}
 A&=T+W-\Omega L_z-\mu+Q(\rho_0)+\rho_0Q'(\rho_0),\\
 B&=Q'(\rho_0)\psi_0^2.
 \label{eq:bdg_blocks}
\end{align}
Since $L_z^*=-L_z$,
\begin{equation}
 -A^*=-T-W-\Omega L_z+\mu-Q(\rho_0)-\rho_0Q'(\rho_0).
 \label{eq:bdg_rotation_sign}
\end{equation}
For the density-dependent coupling,
\begin{align}
 \frac{\mathrm{d}g}{\mathrm{d}\rho}&=\frac{g^2}{4\pi \rho},\\
 Q'(\rho)&=N\left[g+\frac{3g^2}{8\pi}+\frac{g^3}{16\pi^2}\right],\\
 Q(\rho)+\rho Q'(\rho)&=N \rho \left[2g+\frac{g^2}{2\pi}+\frac{g^3}{16\pi^2}\right].
 \label{eq:bdg_derivatives}
\end{align}

\subsection{Bogoliubov norm and symmetry sectors}

With $J=\operatorname{diag}(1,-1)$, the operator $J\mathcal L$ is
Hermitian for the stationary conservative problem. The Bogoliubov norm is given as
\begin{equation}
 \kappa=\int\mathrm{d}^2r\,[|u|^2-|v|^2].
 \label{eq:bdg_norm}
\end{equation}
Complex-frequency modes, which signal dynamical instability, have zero Bogoliubov norm, $(\varepsilon-\varepsilon^*)\kappa=0$. Real frequencies are classified by the sign of $\kappa$. A real mode with $\varepsilon\kappa<0$ has negative quadratic energy in
the rotating frame, and it is a signature of the thermodynamic (energetic) instability. The conjugation leads to symmetry $(u,v,\varepsilon)\mapsto(v^*,u^*,-\varepsilon^*)$.

For antisymmetric background $\psi_0(r,\phi)=-\psi_0(r,\phi+\pi)$, then $\rho_0$, $Q$, $Q'$, and $\psi_0^2$ are $\pi$-periodic. If $P_\pi f(r,\phi)=f(r,\phi+\pi)$, and $P_\pi\psi_0=-\psi_0$, we have
\begin{equation}
 [\mathcal L,\operatorname{diag}(P_\pi,P_\pi)]=0.
 \label{eq:bdg_parity}
\end{equation}
With these restrictions, the BdG problem separates into odd and even harmonic sectors. Odd harmonics preserve the background antisymmetry, and even harmonics break it.

We expand both components into Fourier channels,
\begin{equation}
 u=\sum_l u_l(r)e^{il\phi},\qquad
 v=\sum_l v_l(r)e^{il\phi}.
\end{equation}
We define coefficients
\begin{align}
 a(r,\phi)&=W(r)-\mu+Q(\rho_0)+\rho_0Q'(\rho_0),\\
 b(r,\phi)&=Q'(\rho_0)\psi_0^2,
 \label{eq:angular_coefficients}
\end{align}
with Fourier components
\begin{align}
 a_p(r)&=\frac{1}{2\pi} \int_0^{2\pi} a(r,\phi) e^{-i p \phi} \dd \phi,\\
 b_p(r)&=\frac{1}{2\pi} \int_0^{2\pi} b(r,\phi) e^{-i p \phi} \dd \phi.
 \label{eq:angular_coefficients_Fourier}
\end{align}
Then we define the angular matrix elements as
\begin{equation}
    A_{lk} = (T_l-\Omega l) \delta_{lk} + a_{l-k}, \qquad B_{lk}=b_{l-k},
\end{equation}
where $T_l = -\frac{1}{2} \qty(\dv[2]{r}+\frac{1}{r} \dv{r})+\frac{l^2}{2r^2}$. Since complex conjugation maps $e^{il\phi}$ to $e^{-il\phi}$, the lower diagonal block has matrix elements $[-A^*]_{lk}=-\overline{A_{-l,-k}}$, and analogously for $B_{lk}$.

\subsection{Axisymmetric vortices and the Townes limit}
For $\psi_0=f_s(r)e^{is\phi}$ with real $f_s$, we use
\begin{equation}
 u(\mathbf r)=u_{m}(r)e^{i(s+m)\phi},\qquad
 v(\mathbf r)=v_{m}(r)e^{i(m-s)\phi}.
 \label{eq:supp_bdg_radial_ansatz}
\end{equation}
The physical perturbation contains angular harmonics $s+m$ and $s-m$. We define
\begin{align}
 A_l^{(0)}&=T_l+W-\mu+Q(\rho_0)+\rho_0Q'(\rho_0),\\
 B_r&=\rho_0Q'(\rho_0),\qquad \rho_0=f_s^2.
\end{align}
The general problem reduces to independent radial blocks,
\begin{equation}
 \begin{pmatrix}
 A_{s+m}^{(0)}-\Omega(s+m)&B_r\\
 -B_r&-A_{m-s}^{(0)}-\Omega(m-s)
 \end{pmatrix}
 \begin{pmatrix}u_{m}\\v_{m}\end{pmatrix}
 =\varepsilon_{\rm rot}
 \begin{pmatrix}u_{m}\\v_{m}\end{pmatrix},
 \label{eq:bdg_radial}
\end{equation}
where $\mu=\mu_{\rm lab}-\Omega s$ and
$\varepsilon_{\rm rot}=\varepsilon_{\rm lab}-m\Omega$.
Taking $\Omega=0$ recovers the laboratory radial equations, which are used for the vortex background.

\begin{figure}[t]
 \includegraphics[width=0.98\textwidth]{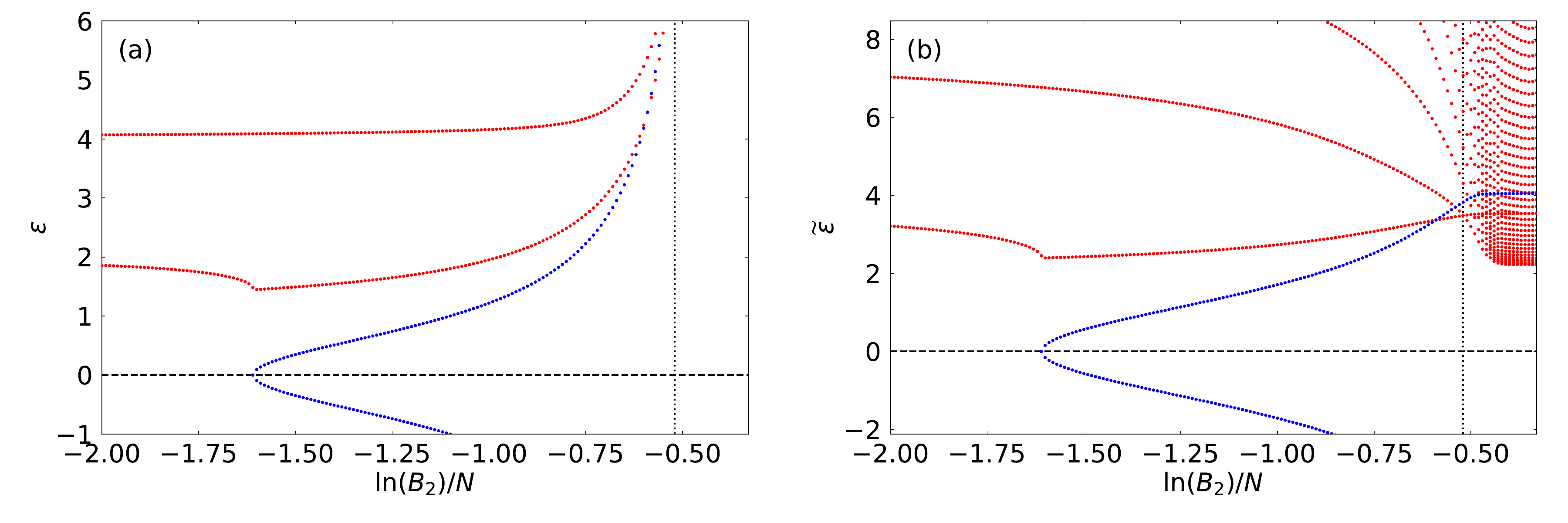}
 \caption{BdG spectrum for $N=50$ and $m=2$ in (a) the harmonic units and (b) rescaled units $\tilde \varepsilon =  R^2 \varepsilon$. The dashed black vertical line shows the predicted crossover point.}
    \label{fig:fig9_BdG_units}
\end{figure}

For a constant critical coupling $NG(\rho)=N G_0 = g_{\rm c}(s)$, we have
$Q=g_{\rm c}(s)\rho$ and $Q'=g_{\rm c}(s)$, retrieving the usual diagonal term
$2g_{\rm c}(s)\rho_0$ and pairing $g_{\rm c}(s)f_s^2$.
For the free-space Townes solution in Eq.~\eqref{eq:townes_normalized}, we use
$\mu_{\rm lab}=-1/(2R_{\rm T}^2)$ and $g_{\rm c}(s)=-\pi C_s$.
With $x=r/R_{\rm T}$, $R^2=R_{\rm T}^2M_{2,s}/C_s$, and
$\widetilde\varepsilon=R^2\varepsilon_{\rm lab}$, Eq.~\eqref{eq:bdg_radial} becomes
\begin{equation}
 \begin{pmatrix}
 -\partial_x^2-\frac{1}{x}\partial_x
   +\frac{(s+m)^2}{x^2}+1-2F_s^2&-F_s^2\\
 F_s^2&\partial_x^2+\frac{1}{x}\partial_x
   -\frac{(m-s)^2}{x^2}-1+2F_s^2
 \end{pmatrix}
 \begin{pmatrix}u_{m}\\v_{m}\end{pmatrix}
 =\frac{2C_s}{M_{2,s}}\widetilde\varepsilon\begin{pmatrix}u_{m}\\v_{m}\end{pmatrix},
 \label{eq:bdg_townes}
\end{equation}
where $M_{2,s}=\int_0^\infty x^3 F_s^2(x) \,\mathrm{d} x$. This fixes the frequency convention used to compare the trapped gGPE and free-space Townes values. Fig.~\ref {fig:fig9_BdG_units} shows the BdG spectrum in harmonic and rescaled units.

\subsection{Krein collisions and instability onset}
\label{app:collision}

To better visualize the Krein collision and bifurcation, we analyze a simplified two-mode model~\cite{FlynnNJoP2020}. We consider two coupled modes with opposite signs of the Bogoliubov norm $\kappa$, whose effective Bogoliubov matrix is
\begin{equation}
 \mathcal{L}(p)=
 \begin{pmatrix}
 \alpha(p) & \beta(p) \\
 -\beta^*(p) & \gamma(p)
 \end{pmatrix},
 \label{eq:two_mode}
\end{equation}
where $\alpha(p)$ and $\gamma(p)$ are real, $\beta(p)$ is complex, and $p=\ln (B_2)/N$ is the interaction strength driving the collision and bifurcation. This $2 \times 2$ problem gives eigenvalues in form
\begin{equation}
    \omega_\pm = \underbrace{\frac{\alpha+\gamma}{2}}_{\tilde \omega(p)} \pm \sqrt{\underbrace{\qty(\frac{\alpha-\gamma}{2})^2 - \abs{\beta}^2}_{D(p)}}.
\end{equation}
If 
\begin{itemize}
    \item $D>0$, two real frequencies $\omega_\pm=\tilde \omega \pm \sqrt{D}$,
    \item $D<0$, a complex-conjugate pair $\omega_\pm = \tilde \omega \pm i\sqrt{-D}$,
    \item $D=0$, two degenerate modes $\omega_+=\omega_- = \tilde \omega$.
\end{itemize} 
At the collision point $p_c$, we expect $D=0$. We expect that locally near the transition point $\omega(p)$ is smooth and can be approximated as
\begin{equation}
    D(p) \simeq D'(p_c) (p-p_c),
\end{equation}
with $D'(p_c) \equiv a < 0$. And therefore, for two real frequencies ($p<p_c$), we expect separation between the real eigenfrequencies to follow
\begin{equation}
    \abs{\omega_+ - \omega_-} \simeq 2 \sqrt{a(p-p_c)},
\end{equation}
and for the complex mode ($p>p_c$)
\begin{equation}
    \abs{\operatorname{Im} \omega_\pm} \simeq \sqrt{a(p_c-p)}.
\end{equation}
For the bifurcation point $p_b$, we can derive similar conditions, 
\begin{equation}
    D(p) \simeq D'(p_b)(p-p_b)
\end{equation}
now with $D'(p_b) \equiv a>0$. For the complex pair ($p<p_b$), we have
\begin{equation}
    \abs{\operatorname{Im} \omega_\pm} \simeq \sqrt{a(p_b-p)},
\end{equation}
and for the distance between energies of the real pair ($p>p_b$)
\begin{equation}
    \abs{\omega_+ - \omega_-} \simeq 2 \sqrt{a(p-p_b)},
\end{equation}

\section{Energy of rotating unbalanced droplet pairs}
\label{app:pairs}

\begin{figure}[t]
 \includegraphics[width=0.5\textwidth]{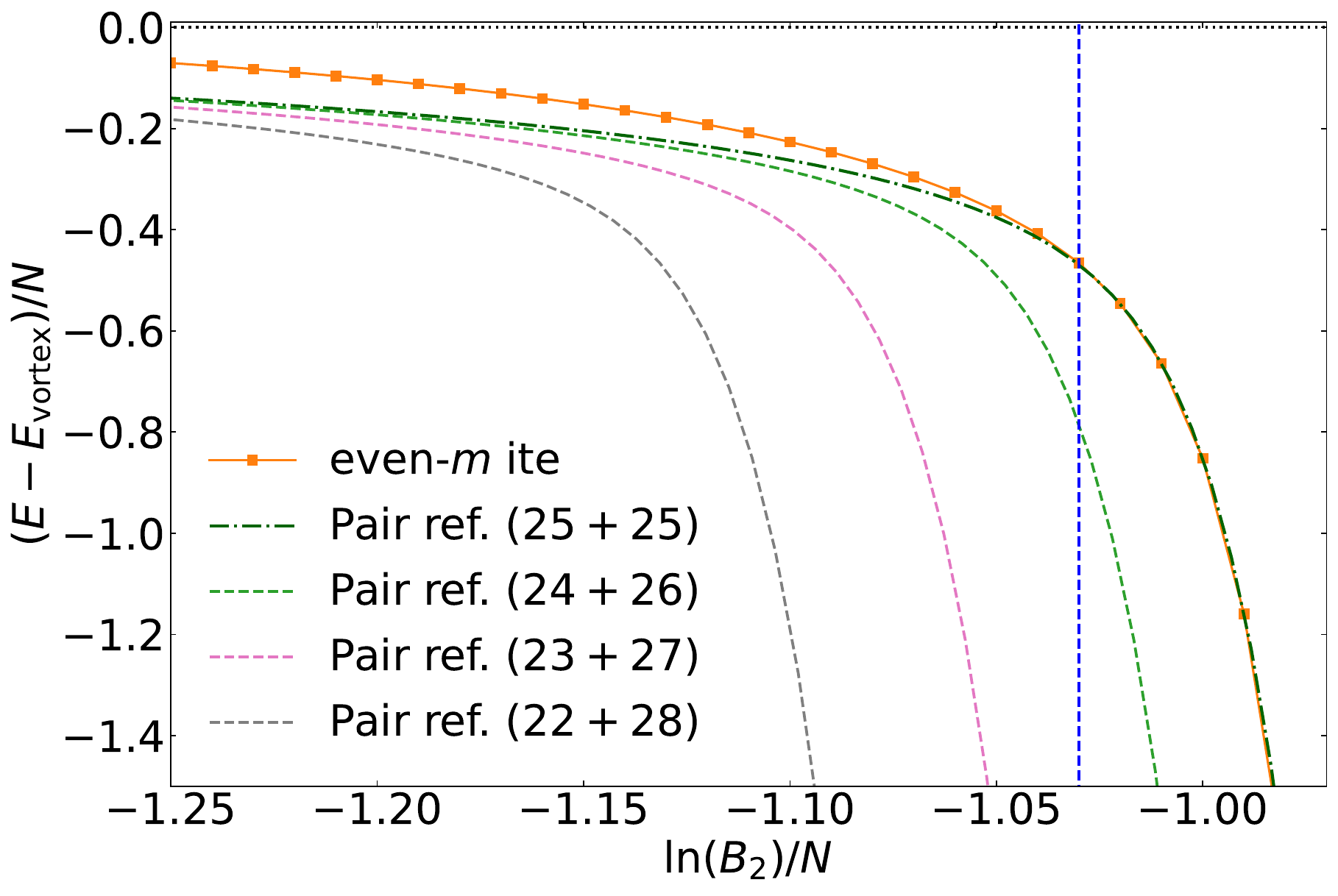}
 \caption{Energy relative to the stationary vortex energy $E-E_{\rm vortex}$, for $N=50$ as a function of $\ln(B_2)/N$. The orange curve with square markers shows the antisymmetry-restricted stationary branch (even-$m$ ite; `ite' stands for imaginary-time evolution). The dot-dashed and dashed lines show reference energies of the rotating $s=0$ droplet pairs with different unbalanced populations. The vertical blue dashed curve marks the vanishing of the symmetry-breaking instability of the antisymmetry-restricted stationary branch at $\ln(B_2)/N=-1.03$.}
    \label{fig:fig10_energy_pairs}
\end{figure}

Figure~\ref{fig:fig10_energy_pairs} compares the antisymmetry-restricted imaginary-time propagation results with the reference configurations consisting of two balanced and unbalanced droplets. The reference energy of the pairs is
\begin{equation}
     E_{\rm pair}^{\rm ref}(N,B_2) =    \widetilde E_0(N_1,B_2) + \widetilde E_0(N_2,B_2) +N, 
     \label{eq:app_Epair}
\end{equation}
where $\widetilde E_0(N_i,B_2) = E_0(N_i,N/N_i B_2)$ with $E_0$ as  total ground-state energy of the $s=0$ droplet and $N=N_1+N_2$.

When the antisymmetry-restricted stationary branch becomes a well-separated droplet pair, the balanced reference pair accurately reproduces its energy. Uneven droplet pairs have lower reference energies and contribute to the thermodynamic instability. However, the existence of lower-energy states does not imply exponential growth of perturbations; thus, the state can remain dynamically stable for interactions $\ln(B_2)/N>-1.03$.

\section{Angular-momentum decomposition and perturbation amplitudes}
\label{app:channels}

To characterize the growth of azimuthal perturbations during the real-time evolution, we decompose the wavefunction into angular-momentum channels
\begin{equation}
\psi(r,\phi,t)=\sum_{l}\psi_l(r,t)e^{i l \phi},
\end{equation}
and integrate over the angle to obtain the radial profiles for each angular channel
\begin{equation}
     \psi_l(r,t)=\frac{1}{2\pi}\int_0^{2\pi}
       \psi(r,\phi,t)e^{-il\phi}\,\mathrm{d}\phi,
\end{equation}
with the population
\begin{equation}
 p_l(t)=2\pi\int_0^\infty r|\psi_l(r,t)|^2\,\mathrm{d}r,
 \qquad \sum_l p_l=1.
\end{equation}
For an $s=1$ vortex state background, the BdG perturbation with index $m$ contains $l=1\pm m$ harmonics. We define the corresponding amplitude as
\begin{equation}
A_m(t)=\sqrt{2\pi}
\left[\sqrt{p_{1+m}(t)}+\sqrt{p_{1-m}(t)}\right],
\qquad m\geq1,
\label{eq:app_am}
\end{equation}
and $A_0(t)=\sqrt{2\pi p_1(t)}$ for $m=0$. In the linear regime dominated by a single growing BdG mode, $A_m(t)\propto e^{\gamma_m t}$, with $\gamma_m=\abs{\operatorname{Im}\varepsilon_m}$. Beyond this regime, $A_m$ still measures the paired harmonic populations, but its growth can also reflect nonlinear mixing between angular channels. 

\begin{figure}[t]
 \includegraphics[width=0.98\textwidth]{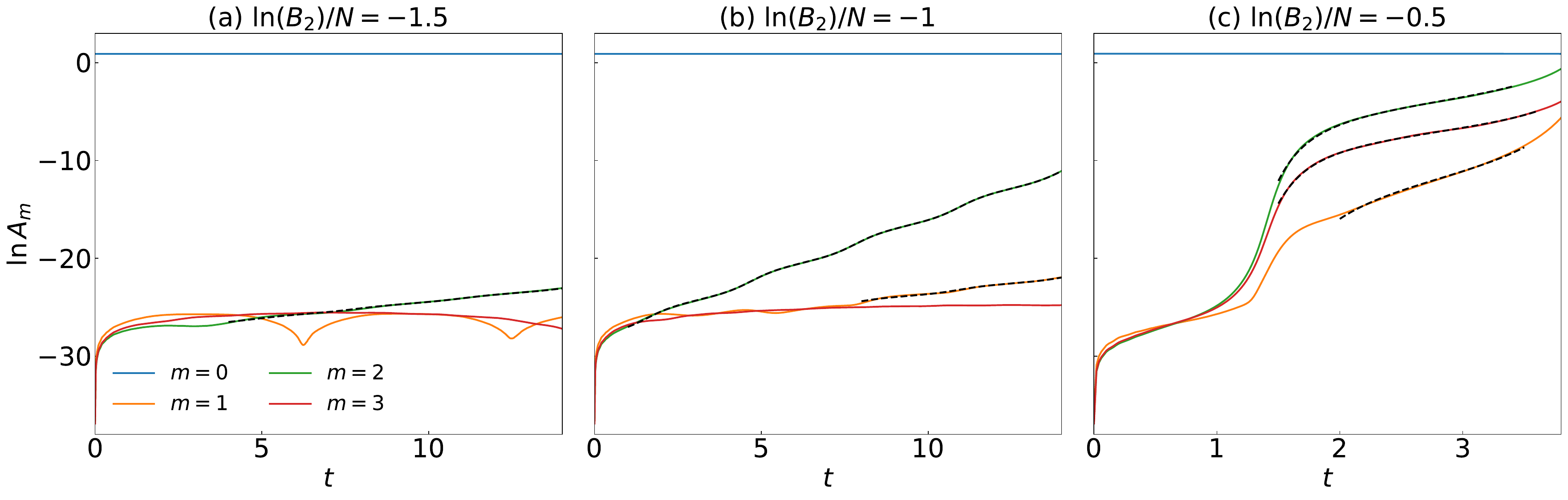}
 \caption{Angular-channel amplitudes $A_m$ for $N=50$ and different interaction strengths $\ln (B_2)/N=-1.5,-1.0,-0.5$. Dashed black lines show fits used to extract the growth rates.
 }
    \label{fig:fig10_dynamics}
\end{figure}

Figure~\ref{fig:fig10_dynamics} and Tab.~\ref{tab:quench_C_vs_bdg_other} show the postquench angular amplitudes $A_m$ and fitted $C_m$ coefficients compared with BdG predictions. We see that the relative error of this comparison grows with the interaction strength. Moreover, for $\ln (B_2)/N=-0.5$, we observe additional non-linear mixing for $m=1$ channel, where  $C_1 \simeq C_2 + C_3$ is consistent with quadratic mixing of the $m=2$ and $m=3$ perturbations. Their mixing drives the growth of a channel with $m=3-2=1$.

\begin{table*}[t]
\centering
\scriptsize
\setlength{\tabcolsep}{2pt}
\renewcommand{\arraystretch}{1.1}

\begin{minipage}[t]{0.32\textwidth}
\centering
\textbf{$\ln(B_2)/N=-1.5$}\\
\resizebox{\linewidth}{!}{%
\begin{tabular}{rccc}
\hline
$m$ & $C_m$ & $|\operatorname{Im}\tilde\varepsilon|$
& $C_m/|\operatorname{Im}\tilde\varepsilon|$ \\
\hline
2 & 0.555095 & 0.564286 & 0.984 \\
\hline
\end{tabular}}
\end{minipage}\hfill
\begin{minipage}[t]{0.32\textwidth}
\centering
\textbf{$\ln(B_2)/N=-1$}\\
\resizebox{\linewidth}{!}{%
\begin{tabular}{rccc}
\hline
$m$ & $C_m$ & $|\operatorname{Im}\tilde\varepsilon|$
& $C_m/|\operatorname{Im}\tilde\varepsilon|$ \\
\hline
2 & 1.713200 & 1.708962 & 1.002 \\
1 & 0.579594 & 0.599223 & 0.967 \\
\hline
\end{tabular}}
\end{minipage}\hfill
\begin{minipage}[t]{0.32\textwidth}
\centering
\textbf{$\ln(B_2)/N=-0.5$}\\
\resizebox{\linewidth}{!}{%
\begin{tabular}{rccc}
\hline
$m$ & $C_m$ & $|\operatorname{Im}\tilde\varepsilon|$
& $C_m/|\operatorname{Im}\tilde\varepsilon|$ \\
\hline
2 & 4.491820 & 3.939337 & 1.140 \\
1 & 7.700470 & 2.321482 & 3.317 \\
3 & 4.068710 & 3.490116 & 1.166 \\
\hline
\end{tabular}}
\end{minipage}

\caption{Fitted quench coefficients $C_m$ compared with the stationary BdG reference $|\operatorname{Im}\tilde\varepsilon|$.}
\label{tab:quench_C_vs_bdg_other}
\end{table*}

\section{Numerical methods and accuracy}
\label{app:numerics}
We calculated the vortex radial profiles using the legacy code~\cite{CodePRL}, whose numerical scheme and accuracy we discuss in Ref.~\cite{SuchorowskiPRL2026}. For each parameter set, we calculated the radial profile on an $N_r=6000$-point grid. For all 2D calculations, we use polar grid $N_r \times N_\phi$ with $N_r=N_\phi = 1000$. For radial BdG calculations, we used a $N_r=3000$ grid. For any calculation using the radial vortex profile at lower resolution than the originally obtained states, we downsample the original 6000-point vortex profile by retaining points from the original grid. We do not interpolate or extrapolate the profile. 

We performed the 2D imaginary- and real-time evolution, variational calculation, and BdG analysis using a new version of the code~\cite{data_vortex_repo}. Below, we discuss the numerical schemes employed and the accuracy of the calculations. 

We discretize the generalized gGPE on a polar grid using a finite-difference method to approximate the operators, and we also perform a Fourier expansion in angular channels for the kinetic operator. We obtain stationary states via a preconditioned constrained imaginary-time evolution by normalized-gradient flow~\cite{BaoJoSC2004}, adjusting the rotation frequency $\Omega$ during propagation to fix the angular momentum. We use an adaptive timestep ranging from $\dd t=0.1$ to $1e-12$. In this scheme, we accept only steps that decrease the energy. We treat the stationary residual as the convergence condition~\cite{AntoineJCP2017}
\begin{equation}
\mathcal{R}  = \frac{\left|  \left[\hat{H}_{\mathrm{gGPE}}^{\rm rot}[\psi]-\mu_{\rm rot}\right]\psi  \right|_2}{|\psi|_2},
\end{equation}
where $\mu_{\rm rot}$ is chemical potential and $\hat{H}_{\mathrm{gGPE}}^{\rm rot}[\psi]$ is the gGPE operator in the rotating frame. 

We set a target stationary residual of $\mathcal{R}<1e-7$ checked every 20 iterations for five consecutive checks, with errors in the norm and angular momentum below $1e-11$. In all reported interaction regimes, the states did not reach the required precision, suggesting the required accuracy was too strict, and the computations stopped with either after no accepted steps were found or after reaching the maximum number of iterations. Nevertheless, all presented results reached $\mathcal{R}<1e-5$, which we accepted as converged after individual inspection. We note this explicitly, as the open-access dataset with all presented computation results~\cite{data_vortex_repo} contains scripts that read the errors and report them.

Moreover, we use an adaptive grid size: we decrease the maximum value of $r_{\rm max}$ at fixed $N_r$, and interpolate the state onto the new grid when the population outside $r_{\max}$ is below $1e-8$. This scheme describes the contracting state more precisely; however, it is less beneficial than for the $s=0$ droplet, since the density peaks are not localized at $r=0$. The propagation also terminates when no accepted steps are found (for instance, when the state's energy does not change for all allowed step sizes) and when the droplet width becomes too small relative to the grid resolution. The first case requires manually checking state convergence and the residual to accept the result. We do not present results where the droplets become unresolved: for all-$m$ propagation, $\ln (B_2)/N > -2.01$, and for even-$m$, $\ln (B_2)/N > -0.95$. Calculations with a higher grid density would allow stronger interaction convergence.

For the real-time evolution, we use a second-order symmetric finite-difference approximation for the time derivative and the Crank-Nicolson method~\cite{Crank_Nicolson_1947} for the kinetic operator for each angular-momentum Fourier component. We adjust the time step by comparing the state after the time step to two half steps, with an absolute tolerance of $1e-9$. The step is accepted when $\frac{1}{3} \norm{\psi_{\rm halfs}-\psi_{\rm full}}_2 \leq 1e-9$. During the evolution, we monitor the drift of the energy, angular momentum, and norm. In the dynamics shown in Fig.~\ref{fig:fig6_dynamics} and ~\ref{fig:fig10_dynamics}, the relative energy change $\abs{E(t=0)-E(t)}/\abs{E(t=0)}$ remains below $1e-6$. The relative norm and angular momentum errors in the presented results are below $1e-10$ and $1e-13$, respectively.

For both real- and imaginary-time evolution, we check for ill-defined pole behavior of the interaction term. The interaction term diverges when the physical density $n=N\abs{\psi}^2 = NB_2/\alpha$. This happens at low densities and the interaction term is dominated by positive $g^2$. For this reason, if any pointwise density matches the pole condition, we reject this step and repeat it with a halved timestep.

For the radial BdG problem, we solve the eigenvalue problem with shift-invert Arnoldi iteration~\cite{LehoucqARPACK}, tolerance $1e-9$, and multiple spectral shifts targeting a specific energy region of the spectrum. For the 2D BdG problem, the Arnoldi tolerance is $10^{-10}$. In that case, $m$ sectors with the given symmetry are mixed. We used Fourier channels with $|l|=32$, $64$, or $128$, corresponding to $129$ even and $128$ odd harmonics at maximum. We increased the Fourier basis size when background-state decomposition in Fourier angular channels showed population above $1e-6$ for a given $|l|$ cutoff or when the scaled residuals of each mode exceeded $1e-7$. For $\ln (B_2)/N=-1.0$, the residuals increase to $1e-5$, and for $\ln (B_2)/N>-0.95$, they exceed $1e-3$, suggesting that stronger interaction requires $|l|>128$. For this reason, we present the spectrum up to $\ln (B_2)/N=-1.0$. For $\ln (B_2)/N > -0.95$, we also did not calculate the necessary properly converged stationary background, which limits the accuracy of BdG calculations. The background tolerance and Arnoldi tolerance might lead to spurious splittings of up to the order of $1e-3$ for the near-zero eigenvalues (like Goldstone, global-phase modes), therefore we investigate their eigenvectors to distinguish physical zero-energy excitations.

\bibliography{apssamp}

\end{document}